\documentclass[aps,pra,reprint,onecolumn,amsmath,amssymb,superscriptaddress,longbibliography]{revtex4-2}
\usepackage{array}[=2016-10-06]
\usepackage{graphicx}
\usepackage{url}
\usepackage{booktabs}
\usepackage{multirow}
\usepackage{makecell}
\usepackage{textcomp}
\usepackage{subfigure}
\usepackage{phonetic}
\usepackage{extarrows}
\usepackage{color}
\usepackage[colorlinks,citecolor=blue,linkcolor=blue,urlcolor=blue]{hyperref}
\usepackage{orcidlink} 

\begin{document}
\title{Estimating the real part of thin-film Kerr susceptibility from cavity photon correlations}

	\author{Guo-Hua Lv}
	\affiliation{Department of Physics, College of Science, Yanbian University, Yanji, Jilin 133002, China}
	\affiliation{Institute of Quantum Science and Technology, Yanbian University, Yanji, Jilin 133002, China}
	\author{Rui Hou}
	\affiliation{Department of Physics, College of Science, Yanbian University, Yanji, Jilin 133002, China}
	\affiliation{Institute of Quantum Science and Technology, Yanbian University, Yanji, Jilin 133002, China}
	\author{Xue Han\,\orcidlink{0009-0000-3324-7462}}\email{xuehan@ybu.edu.cn}
	\affiliation{Department of Physics, College of Science, Yanbian University, Yanji, Jilin 133002, China}
	\affiliation{Institute of Quantum Science and Technology, Yanbian University, Yanji, Jilin 133002, China}
	\affiliation{Department of Physics, Ulsan National Institute of Science and Technology, Ulsan 44919, Republic of Korea}
	\author{Hong-Fu Wang\,\orcidlink{0000-0002-6778-6330}}\email{hfwang@ybu.edu.cn}
	\affiliation{Department of Physics, College of Science, Yanbian University, Yanji, Jilin 133002, China}
	\affiliation{Institute of Quantum Science and Technology, Yanbian University, Yanji, Jilin 133002, China}
	\affiliation{Institute for Interdisciplinary Quantum Information Technology, Jilin Engineering Normal University, Changchun, Jilin 130052, China}
	\affiliation{Jilin Engineering Laboratory for Quantum Information Technology, Changchun, Jilin 130052, China}
	\author{Shou Zhang\,\orcidlink{0009-0006-5134-5203}}\email{szhang@ybu.edu.cn}
	\affiliation{Department of Physics, College of Science, Yanbian University, Yanji, Jilin 133002, China}
	\affiliation{Institute of Quantum Science and Technology, Yanbian University, Yanji, Jilin 133002, China}

\begin{abstract}
	The Kerr response of a thin film modifies the photon
	correlations of a weakly driven optical cavity even
	when the induced frequency shift is smaller than the
	cavity linewidth $\kappa$. We use the equal-time
	second-order correlation to estimate the effective
	cavity Kerr coefficient $U$ and propagate its
	uncertainty to the real part of the in-plane
	third-order susceptibility of the film.
	We compare two operating detunings for ideal
	photon-number measurements on independently
	prepared cavity steady states.
	For $U/\kappa=0.05$, $0.10$, and $0.20$,
	near the positive-detuning information maxima
	and without two-photon loss, the correlation
	estimator retains more than $99.7\%$ of the
	Fisher information of the full photon-number
	distribution but only $8.4$--$10.4\%$ of the
	intracavity steady-state quantum Fisher information.
	At the correlation minimum, the depth-based
	estimate of $U$ is insensitive to detuning errors
	to first order and has unit fractional sensitivity
	to the linewidth.
	For $U/\kappa=0.10$, achieving a $20\%$ relative
	statistical uncertainty in $U$ at the minimum
	requires approximately twice as many preparations
	as near the information maximum.
	Quantizing the displacement field gives a
	conversion prefactor of $-3/8$, so that a positive
	susceptibility produces a negative Kerr coefficient,
	and in the weak-drive limit a symmetric detuning
	scan separates the Kerr contribution from
	two-photon loss.
	Absolute susceptibility estimation requires a
	calibrated background Kerr contribution and
	coated-cavity mode overlap, as well as a constraint
	on two-photon loss at the probe wavelength.
	In the uniform-overlap model, independent relative
	uncertainties of $1\%$ in linewidth and $10\%$ each
	in area and thickness yield a $22.4\%$ relative
	uncertainty in the susceptibility from calibration alone.
\end{abstract}

\maketitle

\section{Introduction}\label{sec.1}

The third-order optical nonlinearity of an atomically thin material is often
measured by Z-scan, third-harmonic generation or four-wave mixing. A
time-resolved Z-scan determination of the nonlinear refractive index of
large-area monolayer molybdenum disulfide (MoS$_2$) at telecom wavelengths has recently been reported
\cite{ChewJNOPM2024}, and four-wave mixing in silicon-carbide resonators with a high quality factor $Q$
has measured the Kerr index wafer by wafer \cite{LiPRA2023}. Intense optical excitation can introduce
	thermal effects, nonlinear absorption, and
	photodamage~\cite{ParadisanosAPL2014}; in the time-resolved Z-scan of Ref.~\cite{ChewJNOPM2024}, a cumulative thermal lens of opposite sign had to be separated in time from the electronic Kerr response,
	motivating alternative approaches to nonlinear
	material characterization under weak excitation. In a cavity, the first photon shifts the resonance seen by the second, the mechanism underlying photon blockade \cite{ImamoluPRL1997,BirnbaumN2005}. Even for a shift below the linewidth, the depth and position of the equal-time correlation minimum depend on the cavity Kerr coefficient $U$. The forward problem---given $U$, compute the equal-time second-order correlation $g^{(2)}(0)$---has been worked out for Kerr cavities, Kerr dimers,
coupled cavities with Kerr or second-order nonlinearities, and optomechanical
systems \cite{TangNL2025,OhadiPRA2026,MajumdarPRB2013,FlayacSR2015a,ShenPRA2024,LingPRR2023}. In
cavity quantum electrodynamics and hybrid optomechanical systems a Kerr, cross-Kerr, two-photon or second-order nonlinearity strengthens the blockade
\cite{SarmaJPBAMOP2018,DingAPL2025,YuanQIP2022,YangOE2021,BhattPS2021,ZhouPRL2025,ChangPRA2026}.

Quantum estimation of Kerr resonators supplies part of that background. Xie
\textit{et al.} study the quantum measurement precision of the Kerr nonlinearity in a
driven-dissipative system, including super-Heisenberg scaling of the precision
with the average photon number
\cite{XieRIP2022}; Asjad
\textit{et al.} compute the joint quantum Fisher information (QFI) for loss and nonlinearity
in a driven-dissipative Kerr resonator and show that the Fisher information
of quadrature detection oscillates in time and repeatedly approaches the QFI
of each parameter
\cite{AsjadPRR2023}; Notarnicola \textit{et al.} treat an open lossy or dephasing channel
with a fixed time, where single-parameter bounds are not jointly attainable
\cite{NotarnicolaAQ2024}; Rossi \textit{et al.} use a known Kerr term to sharpen the
estimation of loss \cite{RossiPRA2016}. These studies quantify precision for
resonator or channel parameters. Recent blockade studies also describe how the
photon correlation varies with coupling in a bimodal Jaynes--Cummings system
and identify the coupling condition for a Kerr dimer \cite{ChangPRA2026,OhadiPRA2026}. Here we address the material-characterization problem
by inferring the effective Kerr coefficient from photon
correlations and propagating both statistical and
calibration uncertainties to the real part of the
film's third-order susceptibility.

We compare the detuning that maximizes the information per independent
preparation on the positive-detuning side with the correlation minimum, where the
depth is first-order insensitive to a detuning error. The counting model
resolves the photon number of one intracavity steady state per preparation
and retains the covariance of the pair and single counts. We then subtract
the host Kerr contribution and include the coated-mode overlap in the
material calibration. An ideal balanced Hanbury Brown--Twiss (HBT) measurement
provides a separate click-counting benchmark in Appendix~\ref{app:hbt}.

The remainder of this paper is organized as follows. Section~\ref{sec.2}
introduces the model and the inversion. Section~\ref{sec.3} develops the
ordered-pair estimator and its comparison with QFI-based bounds, and the conversion to the third-order susceptibility $\chi^{(3)}$ with its calibration uncertainty is presented in Sec.~\ref{sec.4}. Section~\ref{sec.5} discusses two-photon loss and calibration targets, the comparison with Z-scan is presented in
Sec.~\ref{sec.6}, and Sec.~\ref{sec.7} summarizes the main conclusions.
\section{Model and Inversion}\label{sec.2}

We consider a single-mode cavity with a nonlinear medium, described in a frame
rotating at the probe frequency by the Hamiltonian
\begin{equation}
H=\Delta\,a^{\dagger}a+U\,a^{\dagger}a^{\dagger}aa+\Omega\,(a^{\dagger}+a).
\end{equation}
Here $a$ ($a^\dagger$) is the annihilation (creation) operator of the cavity mode, $U$ is the effective Kerr coefficient, $\kappa$ is the cavity energy decay rate (the angular-frequency linewidth), $\Delta=\omega_c-\omega_p$ is the detuning between the cavity resonance frequency $\omega_c$ and the probe frequency $\omega_p$, and $\Omega$ is the drive amplitude; we express the Hamiltonian in angular-frequency units ($\hbar=1$), restoring $\hbar$ in the material conversion.
Unless stated otherwise the drive is
$\Omega=0.01\kappa$. In a dispersive optomechanical implementation, the static correction $-g_0^2/\omega_m$ \cite{SarmaJPBAMOP2018}, where $g_0$ is the single-photon optomechanical coupling and $\omega_m$ the mechanical angular frequency, is included in the reference Kerr shift of Sec.~\ref{sec.4}. It is $-4.5\times10^{-5}\kappa$ for the illustrative parameters in Table~\ref{tab:params}.

\begin{figure*}[!t]
\includegraphics[width=\textwidth]{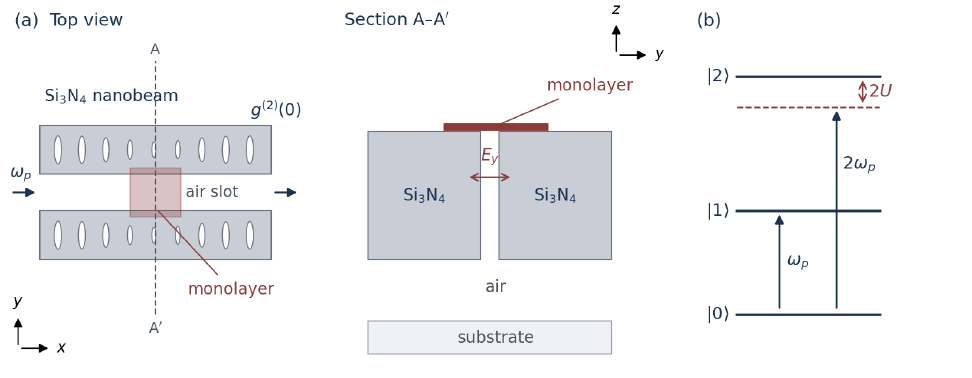}
\caption{(a) Top view and section A--A$'$ of the slotted Si$_3$N$_4$
photonic-crystal nanobeam, following the slot-mode designs of
Refs.~\cite{EichenfieldN2009,DavanoOE2012}, with a monolayer spanning the slot;
the device is driven at $\omega_{p}$ and the transmitted field is monitored
through $g^{(2)}(0)$. The transverse in-plane electric field $E_y$ points along $y$ across the slot. (b) Kerr level ladder at zero single-photon detuning (drawn for
clarity), with the two-photon transition shifted by $2U$ with respect to $2\omega_p$.}
\label{fig:system}
\end{figure*}

The device and the level ladder are sketched in
Fig.~\ref{fig:system}: a slotted Si$_3$N$_4$ nanobeam with the monolayer spanning the slot,
driven at the probe frequency, and the Kerr ladder in which the second single-photon transition frequency differs
from the first by $2U$.

The parameters follow the slot-mode nanobeam designs of the photonic-crystal
optomechanical family \cite{EichenfieldN2009,DavanoOE2012}. The silicon-nitride
analysis of Ref.~\cite{DavanoOE2012} predicts $Q>10^{6}$, mechanical
frequencies in the GHz range, and a zero-point coupling
$g_{0}/2\pi>300\,\mathrm{kHz}$ for Si$_3$N$_4$ at $980\,\mathrm{nm}$
($\approx900\,\mathrm{kHz}$ for Si at $1550\,\mathrm{nm}$). Reference~\cite{DavanoOE2012}
reports the $1550\,\mathrm{nm}$ design in silicon; the Si$_3$N$_4$ $1550\,\mathrm{nm}$
point used here is an extrapolation for the material comparison. We take the probe at
a wavelength $\lambda\approx1550\,\mathrm{nm}$, in the telecom band of the Z-scan
comparison \cite{ChewJNOPM2024}, $\kappa/2\pi=50\,\mathrm{MHz}$ ($Q=\omega_c/\kappa\approx3.9\times10^{6}$),
effective mode volume $V_{\rm eff}=0.01\,\mu\mathrm{m}^{3}$ (scaled from the $0.0236(\lambda/n_0)^{3}$ mode volume of Ref.~\cite{LiIPTL2016} with linear refractive index $n_0=2$ for the nitride),
$\omega_{m}/2\pi\approx1\,\mathrm{GHz}$ and $g_{0}/2\pi=1.5\,\mathrm{MHz}$, used only to estimate the static mechanical correction. The monolayer thickness entering Eq.~(\ref{eq:chi}) is $t=0.65\,\mathrm{nm}$
\cite{RadisavljevicNN2011}. These are design targets, not measured parameters; the combination has not yet been demonstrated in a fabricated coated slot nanobeam.
Table~\ref{tab:params} collects the design parameters.

The dynamics obey
\begin{equation}
\dot\rho=-i[H,\rho]+\kappa\left(a\rho a^{\dagger}-\frac{1}{2}\left\{a^{\dagger}a,\rho\right\}\right).
\label{eq:master}
\end{equation}
Unless otherwise stated, we neglect two-photon loss ($\gamma_2=0$), where $\gamma_2$ is its Lindblad rate coefficient (Sec.~\ref{sec.5}).
The equal-time second-order correlation is $g^{(2)}(0)=\langle a^{\dagger 2}a^2\rangle/\langle a^\dagger a\rangle^2$. 
\begin{table*}[t]
\caption{Design parameters of Sec.~II. The dimensionless geometric overlap factor $\Gamma$ describes the
uniform-field approximation in Sec.~IV. The precision benchmark assumes unit
efficiency for each independent cavity-state preparation.}
\label{tab:params}
\begin{ruledtabular}
\begin{tabular}{lll}
Parameter & Value & Source \\
\hline
Probe wavelength $\lambda$ & $1550\,\mathrm{nm}$ & design, telecom band \\
Linewidth $\kappa/2\pi$ & $50\,\mathrm{MHz}$ ($Q\approx3.9\times10^{6}$) & design \\
Mode volume $V_{\rm eff}$ & $0.01\,\mu\mathrm{m}^{3}$ & design, scaled from Ref.~\cite{LiIPTL2016} \\
Monolayer thickness $t$ & $0.65\,\mathrm{nm}$ & Ref.~\cite{RadisavljevicNN2011} \\
Mechanical frequency $\omega_{m}/2\pi$ & $1\,\mathrm{GHz}$ & design \\
Zero-point coupling $g_{0}/2\pi$ & $1.5\,\mathrm{MHz}$ & design \\
Drive amplitude $\Omega$ & $0.01\kappa$ & protocol \\
Overlap $\Gamma$ (uniform) & $3\times10^{-3}$ & model \\
\end{tabular}
\end{ruledtabular}
\end{table*}

Equation~\eqref{eq:master} is solved in a truncated Fock basis of dimension $N$ (occupations $0,\ldots,N-1$) to obtain $\rho_{\rm ss}$ from $\dot\rho=0$.
In the weak-driving limit the master equation gives
\begin{equation}
g^{(2)}(0)=\frac{\Delta^{2}+\kappa^{2}/4}{(\Delta+U)^{2}+\kappa^{2}/4},
\label{eq:g2}
\end{equation}
which is used for the leading-order inversion and large-$U$ estimates. Finite-drive deviations are quantified in Appendix~\ref{app:num}. The detuning $d$ at the correlation minimum obeys
\begin{equation}
d=\frac{\sqrt{U^{2}+\kappa^{2}}-U}{2},
\qquad
U=\frac{\kappa^{2}-4d^{2}}{4d}.
\label{eq:inv}
\end{equation}
For $U\ll\kappa$, $U\simeq\kappa-2d$: the dip sits at $\kappa/2$ in the vanishing-shift
limit and moves toward resonance by $U/2$ as $U$ grows, and the mapping is
one-to-one over the range of interest.
Equation~\eqref{eq:inv} locates the minimum of the lossless weak-drive spectrum
for $U>0$. For the single-point precision analysis we estimate $U$ from the
measured correlation $\widehat g_{*}$ at a calibrated detuning $\Delta_{*}$. The corresponding estimate $\widehat U$ on
the branch $\Delta_{*}+U>0$ is
\begin{equation}
\widehat U=-\Delta_{*}+
\sqrt{\frac{\Delta_{*}^{2}+\kappa^{2}/4}{\widehat g_{*}}
-\frac{\kappa^{2}}{4}}.
\label{eq:dep}
\end{equation}
At the minimum a small detuning error enters this estimator at second order, and
a fractional linewidth error transfers to $U$ with unit first-order sensitivity.
We quote positive $U$; for $U<0$ the spectrum mirrors,
and the positive root of Eq.~\eqref{eq:inv} locates
a maximum rather than a minimum.
\section{Precision of Ordered-Pair Counting}\label{sec.3}

\subsection{The Ordered-Pair Record and Its Estimator}

Let $n_j$ denote the photon number measured on the $j$th of $M$
independently prepared cavity steady states at fixed drive and detuning.
The photon-number probabilities are $p_n=\langle n|\rho_{\rm ss}|n\rangle$, where $|n\rangle$ is the $n$-photon Fock state. The observed totals are $N_{\rm pairs}=\sum_{j=1}^M n_j(n_j-1)$ and
$N_{\rm singles}=\sum_{j=1}^M n_j$. Their expectations are $M\mu_2$ and $M\mu_1$, respectively, where $\mu_1=\bar n=\langle n\rangle$ is the mean photon number and $\mu_2=\langle n(n-1)\rangle$. Writing $g^{(2)}=g^{(2)}(0)=\mu_2/\mu_1^2$,
the ratio estimator $\hat g^{(2)}=M N_{\rm pairs}/N_{\rm singles}^2$
has the following leading variance and effective information $F_c$ per preparation
in the large-$M$ limit,
\begin{equation}
{\rm Var}(\hat g^{(2)}(0))=\frac{v_{2}}{M},\qquad
F_{c}=\frac{\left(\partial g^{(2)}(0)/\partial U\right)^{2}}{v_{2}},
\label{eq:Fc}
\end{equation}
where $v_2$ is the variance coefficient,
\begin{equation}
v_{2}=\frac{m_{4}-\mu_{2}^{2}}{\mu_{1}^{4}}
+\frac{4\mu_{2}^{2}\left(\langle n^{2}\rangle-\mu_{1}^{2}\right)}{\mu_{1}^{6}}
-\frac{4\mu_{2}\left(m_{3}-\mu_{1}\mu_{2}\right)}{\mu_{1}^{5}},
\label{eq:v2}
\end{equation}
with $m_{3}=\langle n^{2}(n-1)\rangle$ and $m_{4}=\langle n^{2}(n-1)^{2}\rangle$.
The three terms account for the pair-count variance, the singles variance
in the normalization, and their covariance. A single two-photon outcome
contributes two ordered pairs.

In the weak-drive regime $\bar n\ll1$, where the analytic form
of $g^{(2)}(0)$ holds, the covariance and the normalization term are both
subleading to the pair-count term and their sum contributes at relative order
$\bar n$, so Eq.~(\ref{eq:v2}) reduces to
$v_{2}\simeq2\mu_{2}/\mu_{1}^{4}$, and the precision is set by
the pair count alone. The relative variance of $\hat g^{(2)}(0)$ is
$1/(M p_{2})$ and does not depend on the pairing convention; the ordered-pair
factorial moment $n(n-1)$ used here carries the factor of two in $v_{2}$. At
the working points of Table~\ref{tab:prec} this reduction is accurate to
$0.1\%$. Treating the two ordered pairs from a single
two-photon outcome as independent Poisson events
would overestimate $F_c$ by a factor of two.
The local asymptotic variance of the inferred
	$U$ is thus $1/(MF_c)$.
	For each positive $U$, the information-optimal
	detuning $\Delta^{\rm opt}$ is determined by
	maximizing $F_c$ over $\Delta\geq0$, with all
	other system parameters fixed.

\subsection{Fisher Information and Estimation Precision}

The intracavity steady-state QFI $F_q$ with
	respect to $U$ is given by the symmetric logarithmic
	derivative (SLD) formalism~\cite{ParisIJQI2009},
\[
	F_q=2\sum_{i,j:\,w_i+w_j>0}
		\frac{|\langle\phi_i|\partial_U\rho_{\rm ss}
			|\phi_j\rangle|^2}{w_i+w_j},
\]
where $w_i$ and $|\phi_i\rangle$ are the
	eigenvalues and eigenvectors of $\rho_{\rm ss}$,
	respectively. The derivative is taken at fixed
	$\Omega$, $\Delta$, $\kappa$, and $\gamma_2$.
	Both $F_c$ and $F_q$ are evaluated per independently
	prepared steady state. Unlike the steady-state QFI, the QFI of a
	continuously monitored output is defined for a
	measurement duration $T$~\cite{GammelmarkPRL2014}.
	The present comparison assumes a known $\kappa$.
	Joint estimation is discussed in
	Sec.~\ref{sec:joint}. For the same preparations, the Fisher information
	of ideal photon-number-resolving (PNR) measurements is
	\[
	F_{\rm PNR}=\sum_{n:p_n>0}
	\frac{(\partial_U p_n)^2}{p_n}.
	\]
	At the three working points in Table~\ref{tab:prec},
	the ratios $F_c/F_{\rm PNR}$ are $99.761\%$,
	$99.765\%$, and $99.773\%$, respectively,
	with $\gamma_2=0$.
The numerical convergence with respect to
	the Fock-space cutoff $N$ is examined in
	Appendix~\ref{app:num}.

Table~\ref{tab:prec} summarizes the results.
The correlation modulation remains shallow in
the weak-Kerr regime, with minimum values of
$g^{(2)}(0)$ ranging from $0.905$ to $0.672$.
Near the information maximum, the correlation
	estimator retains $8.4$--$10.4\%$ of $F_q$,
	corresponding to local standard errors
	$3.1$--$3.5$ times the quantum
	Cram\'{e}r--Rao bound on the standard deviation,
	$1/\sqrt{MF_q}$.
	At the correlation minimum, the ratio $F_c/F_q$
	increases to $17.5$--$20.5\%$.
	However, both $F_c$ and $F_q$ decrease, requiring
	more preparations for the same counting precision.

For a $20\%$ relative standard error in $U$, the local sample requirement
is $M_{20}=25/(U^2 F_c)$. At the tabulated detunings it is
$6.8\times10^{10}$, $1.6\times10^{10}$ and $3.5\times10^9$ at
$U/\kappa=0.05$, $0.10$ and $0.20$, respectively. At the nominal minimum
the corresponding values are $1.26\times10^{11}$, $3.19\times10^{10}$ and
$8.46\times10^9$. At the reference $M=3.14\times10^{10}$, the relative
counting uncertainties at the minimum are $40.0\%$, $20.2\%$ and $10.4\%$.
This reference value is a common sample budget, not a measurement duration. Appendix~\ref{app:hbt} estimates the duration of a specified continuous coincidence measurement. Predicting a duration for
repeated preparations requires their generation and readout rate.

\begin{figure}[!htbp]
\includegraphics[width=3.5in]{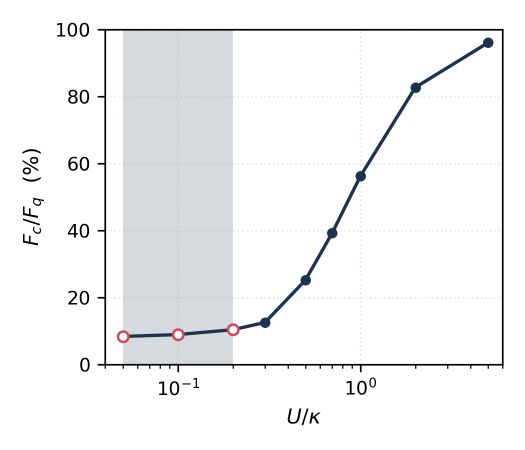}
\caption{Fraction $F_c/F_q$ of the steady-state QFI captured by ordered-pair counting at detunings near the maximum of $F_c$ over $\Delta\geq0$ for each $U$, for independent steady-state preparations. The shaded band marks the weak-Kerr
range and the open circles the points $U/\kappa=0.05$, $0.10$, and $0.20$.}
\label{fig:regime}
\end{figure}

Figure~\ref{fig:regime} shows the dependence of
	$F_c/F_q$ on $U$. The ratio increases from $8.4\%$
	at $U=0.05\kappa$ to $25\%$ at $0.5\kappa$,
	approximately $57\%$ at $\kappa$, and $96$--$97\%$
	at $5\kappa$. However, at $U=5\kappa$, the
	steady-state QFI is
	$F_q=1.280\times10^{-10}\kappa^{-2}$
	(Appendix~\ref{app:num}), approximately four orders
	of magnitude below the weak-Kerr values.
	A larger $F_c/F_q$ therefore does not necessarily
	imply higher absolute estimation precision.
	At the weak-Kerr working points, reducing the
	PNR record to the correlation estimator loses
	less than $0.3\%$ of $F_{\rm PNR}$.
	The remaining gap to $F_q$ arises primarily
	from the PNR measurement itself.

At the two-photon resonance $\Delta=-U$, $g^{(2)}=1+4U^{2}/\kappa^{2}\ge1$
(1.01--1.16 at the working points) and the photons are bunched. Allowing $\Delta<0$, the $F_{c}$ maximum can move farther from
$-U$ to points where $g^{(2)}>1$; the $96$--$97\%$ quoted here is the
$\Delta\ge0$ value. Other optomechanical proposals use mechanical modulation or generalized cross-Kerr interactions to enhance nonlinear effects~\cite{XieADP2022,SolkiPRA2023}. Such mechanisms would require a separate effective-model derivation and background calibration before use in material estimation.

\begin{table*}[t]
\caption{Fixed-detuning protocol with known linewidth. All $M$ independent
preparations are measured at the indicated detuning near the information
maximum. $M_{20}=25/(U^2F_c)$ gives a $20\%$ relative counting uncertainty
on $U$. The two correlation columns give zero-delay values.}
\label{tab:prec}
\begin{ruledtabular}
\begin{tabular}{lcccccccc}
$U/\kappa$ & $\Delta^{\rm opt}/\kappa$ & $d/\kappa$ & $g^{(2)}(0;\Delta^{\rm opt})$ & $g^{(2)}(0;d)$ & $F_{c}\,(\kappa^{-2})$ & $F_{q}\,(\kappa^{-2})$ & $F_{c}/F_{q}$ & $M_{20}$ \\
\hline
0.05 & 0.24 & 0.476 & 0.921 & 0.905 & $1.47\times10^{-7}$ & $1.74\times10^{-6}$ & 8.4\% & $6.8\times10^{10}$\\
0.10 & 0.20 & 0.452 & 0.853 & 0.819 & $1.58\times10^{-7}$ & $1.76\times10^{-6}$ & 9.0\% & $1.6\times10^{10}$\\
0.20 & 0.12 & 0.410 & 0.750 & 0.672 & $1.77\times10^{-7}$ & $1.70\times10^{-6}$ & 10.4\% & $3.5\times10^{9}$\\
\end{tabular}
\end{ruledtabular}
\end{table*}

\begin{figure*}[t]
\includegraphics[width=\textwidth]{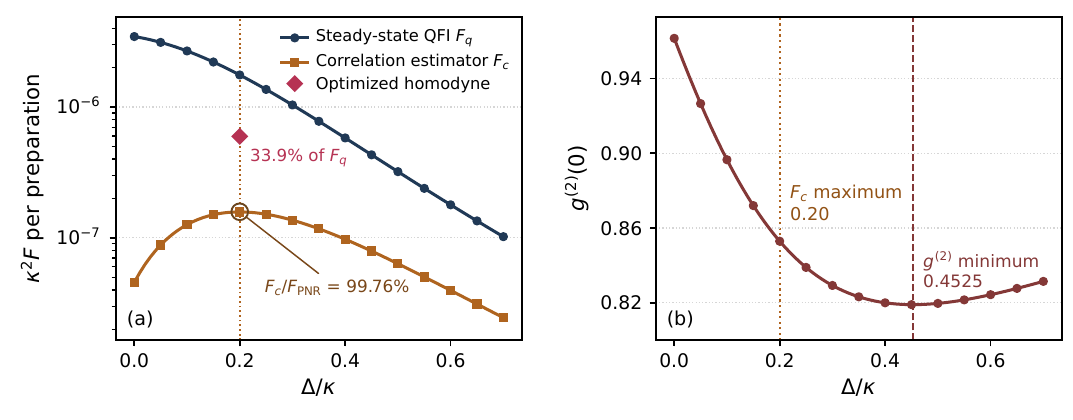}
\caption{(a) Steady-state QFI $F_q$ (circles) and correlation-estimator information $F_c$ (squares) for $U=0.10\kappa$,
$\Omega=0.01\kappa$ and $\gamma_2=0$. Information is given per independently prepared cavity state. The diamond gives the
phase-optimized homodyne information at $\Delta=0.20\kappa$, $33.9\%$ of the local QFI. At the same detuning the open ring gives $F_{\rm PNR}$ for ideal PNR measurements. It overlaps the $F_c$ square at this scale. The labeled ratio is $F_c/F_{\rm PNR}=99.76\%$, while $F_c/F_q=8.97\%$. (b) Equal-time correlation at the same detunings. The
information maximum and the correlation minimum lie near $0.20\kappa$
and $0.4525\kappa$, respectively.}
\label{fig:qcrb}
\end{figure*}

At $U=0.10\kappa$, $F_c$ peaks near $\Delta=0.20\kappa$, whereas the
correlation minimum lies at $0.4525\kappa$ (Fig.~\ref{fig:qcrb}).
The point nearer resonance yields more two-photon events per preparation.
At the minimum, $\partial_\Delta g^{(2)}=0$ suppresses the first-order
response to detuning error. Achieving the same $20\%$ counting precision
there requires about twice as many preparations ($3.19\times10^{10}$
versus $1.58\times10^{10}$).

We compare ordered-pair counting with the homodyne measurement analyzed for the
same model in Ref.~\cite{AsjadPRR2023}, namely detection of an intracavity field
quadrature with the phase optimized. Our comparison is made on the steady
state at fixed detuning. At $U=0.10\kappa$ and $\Delta=0.20\kappa$
homodyne reaches $33.9\%$ of $F_{q}$ while ordered-pair counting reaches
$9.0\%$; at $\Delta=0.45\kappa$ the two capture $33.6\%$ and $18.4\%$, and at
$U=0.20\kappa$, $\Delta=0.40\kappa$ they capture $34.3\%$ and $20.2\%$.
In Ref.~\cite{AsjadPRR2023} the quadrature-detection Fisher information
oscillates in time during the transient dynamics and repeatedly approaches
the QFI; the steady-state fractions above are smaller. Homodyne therefore holds the larger Fisher
information at the three points listed, by a factor of $1.7$--$3.8$, for ideal
measurements on the same cavity state. Quadrature detection requires a phase-stable local oscillator. Photon correlations, by contrast, require no optical
phase reference and provide a Kerr estimate that is
first-order insensitive to detuning errors at the
correlation minimum in the weak-drive limit without
two-photon loss.

\subsection{Output Port}

For a collection port with vacuum input and no coherent bypass, the input-output relation $a_{\rm out}=\sqrt{\kappa_e}a-a_{\rm in}$, where $\kappa_e$ is the collection-port decay rate and $a_{\rm in}$ is the input field, gives
$g^{(2)}_{\rm out}(0)=g^{(2)}_{\rm cav}(0)$. This equality concerns the
normalized correlation. For a steady output measured by two HBT detectors at rates $R_1$ and $R_2$, the expectation of the coincidence count $N_c(T)$ in an observation interval $T$ is approximately
\[
 \mathbb{E}[N_c(T)]\simeq T R_1 R_2\int K(\tau)g^{(2)}_{\rm out}(\tau)\,d\tau ,
\]
where $\tau$ is the inter-detection delay, $K(\tau)$ is the delay-acceptance function, and $\mathbb E$ denotes expectation. The uncertainty of the normalized
coincidence estimate also depends on the covariance of the recorded
counts, including correlations between time windows. The cavity linewidth
alone supplies neither that covariance nor an independent-sample rate.
Appendix~\ref{app:hbt} gives the ideal single-preparation HBT comparison and
quantifies how delay averaging changes the mean correlation. It also gives a finite-window acquisition-time estimate under a sparse-coincidence assumption.

\subsection{Joint Estimation}\label{sec:joint}

We distribute the preparations equally over 81
detunings from $-1.2\kappa$ to $1.2\kappa$,
holding the physical drive and detuning coordinates
fixed when taking derivatives.
The scan-averaged SLD QFI matrix $\overline F$
	for $(U,\kappa,\Delta_0)$, where $\Delta_0$ denotes
	the resonance-frequency offset, gives an effective
	SLD benchmark $1/[(\overline F^{-1})_{UU}]$ of
	$(9.20,8.95,8.06)\times10^{-7}\,\kappa^{-2}$
	per preparation at the three working values of $U$.

The information of the correlation-only estimator
for the same three-parameter fit is
$4.95\times10^{-9}$, $4.93\times10^{-9}$ and
$4.83\times10^{-9}\,\kappa^{-2}$ per preparation,
or $0.54\%$, $0.55\%$ and $0.60\%$ of the
corresponding SLD benchmark, which need not be jointly attainable.
The mean photon-number spectrum provides
	additional constraints on $\kappa$ and $\Delta_0$.
	Including this observable with a free overall
	normalization increases the effective classical
	Fisher information for $U$ to
	$(5.099,5.114,5.154)\times10^{-8}\,\kappa^{-2}$
	per preparation.
	The fixed-detuning and joint-scan results therefore
	correspond to different measurement protocols and
	sets of known parameters.
	
\section{Kerr Susceptibility Estimation and Error Budget}
\label{sec.4}

The fitted Kerr coefficient $U_{\rm fit}\equiv U$
	in Eq.~(1) includes the nonlinear response of the host.
	The background Kerr coefficient $U_{\rm bg}$ is to be obtained
	from a matched uncoated cavity, preferably the same
	cavity before film transfer, accounting for
	coating-induced changes in the host mode overlap
	and static optomechanical correction.
	The linear resonance shift is absorbed into the
	detuning. The film-induced Kerr coefficient is
	$U_m=U_{\rm fit}-U_{\rm bg}$.
The nonlinear refractive index $n_2$ of Si$_3$N$_4$
is of order $10^{-19}\,\mathrm{m^2/W}$
\cite{MossNP2013}.
The relative host and film contributions also depend
on their respective mode overlaps.

The intended in-plane slot mode in Fig.~\ref{fig:system}(a) is predominantly $y$-polarized. Neglecting contributions from other field
	components, we estimate the device-frame component
$\chi=\mathrm{Re}\,\chi^{(3)}_{yyyy}
(-\omega_c;\omega_c,-\omega_c,\omega_c)$.
For a uniform film in a transparent, weakly dispersive cavity with a local, effectively instantaneous Kerr response,
\begin{equation}
	\chi=-\frac{8\varepsilon_0}{3\hbar\omega_c^2}
	\frac{U_m}{\mathcal I_m},
	\qquad
	\mathcal I_m=
	\frac{\displaystyle\int_m|e_y(\mathbf r)|^4\,dV}
	{\displaystyle\left(\int_{\rm all}
		\varepsilon_r(\mathbf r)|\mathbf e(\mathbf r)|^2
		\,dV\right)^2}.
	\label{eq:chi}
\end{equation}
Here $\mathcal I_m$ is the normalized quartic
	mode-overlap integral, $\mathbf e(\mathbf r)$ is
	the electric-field profile of the coated cavity mode,
	$e_y$ is its $y$ component, $\varepsilon_0$ is the
	vacuum permittivity, and $\varepsilon_r(\mathbf r)$
	is the local relative permittivity.
	The numerator is integrated over the film and
	the denominator over the entire mode domain.
A nonuniform susceptibility enters under the
numerator integral (Appendix~\ref{app:chi}).
Positive $\chi$ produces a negative $U_m$, whereas
the branch of the measured spectrum is determined
by $U_{\rm fit}$.

Equation~(\ref{eq:chi}) is consistent with the
	classical Kerr frequency shift in a homogeneous,
	transparent, nondispersive medium,
	$\delta\omega_c=-\omega_c n_2 I/n_0$,
	where $n_0$ is the linear refractive index,
	$I=c_0\hbar\omega_c\bar n/(n_0 V)$ is the intensity,
	$c_0$ is the vacuum speed of light, and $V$ is the
	uniform mode volume.
	Using $n_2=3\chi/(4n_0^2\varepsilon_0c_0)$ and
identifying the mean-field shift with $2U_m\bar n$ gives
$U_m=-3\hbar\omega_c^2\chi/(8\varepsilon_0n_0^4 V)$,
in agreement with Eq.~\eqref{eq:chi} for a uniform mode.
The mode-energy derivation is given in Appendix~\ref{app:chi}.

The dimensionless geometric overlap in Table~\ref{tab:params}
illustrates the effect of film coverage. In the uniform-field model,
$\Gamma\simeq t A_{\rm eff}/V_{\rm eff}$, where $A_{\rm eff}$ is the
film-covered area. Taking $A_{\rm eff}=V_{\rm eff}^{2/3}$ for illustration
with the design values gives $\Gamma\simeq3\times10^{-3}$.
This geometric factor does not determine the normalized quartic overlap
$\mathcal I_m$, which must be calculated for the coated mode or independently
calibrated. For example, inserting
$\mathcal I_m=3.0\times10^{17}\,\mathrm{m^{-3}}$
as an independent trial overlap (not a result of the geometric estimate) and $U_m=0.10\kappa$
at the design linewidth and wavelength gives
$\chi=-1.6\times10^{-17}\,\mathrm{m^2/V^2}$.

Treating $\omega_c$ as known, linear uncertainty
propagation of Eq.~\eqref{eq:chi} gives
\begin{equation}
	\frac{\sigma_\chi^2}{\chi^2}
	=\frac{\sigma_{U_m}^2}{U_m^2}
	+\frac{\sigma_{\mathcal I_m}^2}{\mathcal I_m^2}
	-\frac{2\,\mathrm{Cov}(U_m,\mathcal I_m)}
	{U_m\mathcal I_m}.
	\label{eq:budget}
\end{equation}
Here $\sigma_X$ denotes the standard uncertainty
of $X$ and $\mathrm{Cov}$ denotes covariance.
Reference subtraction gives
$\sigma_{U_m}^2=\sigma_{U_{\rm fit}}^2
+\sigma_{U_{\rm bg}}^2
-2\,\mathrm{Cov}(U_{\rm fit},U_{\rm bg})$.
The reference uncertainty includes the correction
for coating-induced changes in the host mode.

\begin{figure}[t]
\includegraphics[width=3.5in]{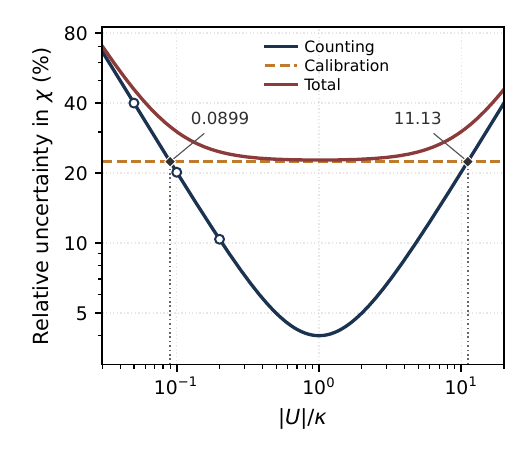}
\caption{Counting, calibration and total relative standard uncertainty in the
uniform-overlap example of Eq.~\eqref{eq:sigU}, with the leading weak-drive counting variance evaluated at the nominal minimum with $M=3.14\times10^{10}$ independent preparations,
$\Omega=0.01\kappa$, unit efficiency and $\gamma_2=0$. The $22.38\%$
calibration contribution assumes $1\%$ linewidth and $10\%$ area and
thickness uncertainties. The counting and calibration contributions are
equal at $|U|/\kappa=0.0899$ and $11.13$ for these inputs.}
\label{fig:design}
\end{figure}

For Fig.~\ref{fig:design}, we adopt a
	uniform-overlap model with fixed dielectric
	weighting, $V_{\rm eff}\propto A_{\rm eff}^{3/2}$,
	and a film-covered volume $tA_{\rm eff}$.
	Consequently,
	$\mathcal I_m\propto tA_{\rm eff}/V_{\rm eff}^2
	\propto t/A_{\rm eff}^2$,
	giving $|\chi|\propto |U_m|A_{\rm eff}^2/t$.
We assume independent linewidth, area and thickness
calibrations, negligible background Kerr contribution
and reference uncertainty, unit detection efficiency,
and negligible residual loss and coherent leakage.
At the nominal correlation minimum $d$, the leading
relative variance is
\begin{equation}
	\frac{\sigma_\chi^2}{\chi^2}
	=\frac{1}{M U^2 F_c(d)}
	+\left(\frac{\sigma_\kappa}{\kappa}\right)^2
	+4\left(\frac{\sigma_A}{A_{\rm eff}}\right)^2
	+\left(\frac{\sigma_t}{t}\right)^2 .
	\label{eq:sigU}
\end{equation}
Here $\sigma_A=\sigma_{A_{\rm eff}}$,
	and the first term represents the counting contribution.
	At $d$, the estimate of $U$ has unit fractional
	sensitivity to $\kappa$, while an independent
	detuning offset enters only to second order.
A shared frequency-scale error is counted once.
Systematic biases arising from loss and detection
are discussed in Sec.~\ref{sec.5}.

For $\sigma_\kappa/\kappa=1\%$ and
$\sigma_A/A_{\rm eff}=\sigma_t/t=10\%$,
the calibration contribution to the relative
standard uncertainty is $22.38\%$.
At $M=3.14\times10^{10}$, the counting
contributions are $40.0\%$, $20.2\%$, and
$10.4\%$, yielding total uncertainties of
$45.8\%$, $30.1\%$, and $24.7\%$,
respectively.
Counting dominates at $U=0.05\kappa$,
whereas calibration dominates at
$U=0.10\kappa$ and $0.20\kappa$.

At $U=0.20\kappa$ and the same $M$,
reducing $\sigma_A/A_{\rm eff}$ to approximately
$6.9\%$ or below would bring the total uncertainty
to $20\%$, provided that the linewidth and thickness
uncertainties remain $1\%$ and $10\%$, respectively.

Figure~\ref{fig:design} shows the counting,
	calibration, and total relative standard
	uncertainties as functions of $|U|/\kappa$.
	The counting contribution decreases from $40.0\%$
	at $|U|/\kappa=0.05$ to $10.4\%$ at $0.20$,
	reaches a minimum near $|U|/\kappa=1$,
	and increases at larger $|U|/\kappa$ as
	two-photon outcomes become rarer and the correlation
	becomes less sensitive to $U$.
	The calibration contribution remains at $22.4\%$,
	with counting-calibration crossings at
	$|U|/\kappa=0.0899$ and $11.13$.
	The precision is calibration-limited between
	these crossings and counting-limited outside them
	within the local variance approximation.
	The crossings shown use the leading weak-drive counting variance and depend on $M$, the drive, and the calibration uncertainties.
	At the upper crossing, only about five two-photon
	outcomes are expected, limiting the applicability
	of the asymptotic variance estimate.

\section{Systematic Errors and Calibration Targets}\label{sec.5}

The statistical analysis above shows that counting dominates only at the smallest of the three Kerr shifts for the reference sample number. At the two larger shifts the calibration term is larger. We therefore discuss calibration requirements and systematic biases.

\textbf{Calibration targets.} A linear transmission or ring-down
measurement supplies the linewidth, and a preliminary scan locates the
minimum. At that minimum, a $1\%$ linewidth uncertainty contributes $1\%$
relative uncertainty to the depth estimate of $U$. For two uniform films
with matched coated-mode overlaps and carrier frequencies, the ratio of
their susceptibilities equals the ratio of their background-subtracted
Kerr shifts. If film coverage or the linear mode changes, the ratio also
depends on the two overlaps in Eq.~\eqref{eq:chi}.

\textbf{Residual port bias.} If a coherent pump reaches the collection path, the
detected operator is $c=\beta-\sqrt{\kappa_{e}}a$, with $\beta$ the transmitted
pump amplitude, and the measured
correlation $\langle c^{\dagger 2}c^{2}\rangle/\langle c^{\dagger}c\rangle^{2}$
differs from Eq.~\eqref{eq:g2} through interference with the coherent
leakage. Its phase affects both the position and the depth of the minimum.
The collected background must be calibrated or its complex amplitude
included in the fit. In the latter case its covariance with $U$ enters the
uncertainty. Figure~\ref{fig:design} assumes negligible residual leakage.

\textbf{Two-photon loss.} Adding $\gamma_2\mathcal D[a^2]\rho$ to
Eq.~\eqref{eq:master}, with the Lindblad dissipator $\mathcal D[L]\rho=L\rho L^\dagger-\{L^\dagger L,\rho\}/2$ for an operator $L$, changes the
weak-drive denominator in Eq.~\eqref{eq:g2} to
$(\Delta+U)^2+(\kappa+\gamma_2)^2/4$. Define
$r=\gamma_2/(2|U_{\rm fit}|)$. On the $U>0$ branch the fractional bias of
the position inverse is $r\kappa/U+r^2$. If the depth is recorded at the
nominal lossless minimum $d$ and inverted with Eq.~\eqref{eq:dep}, the
inferred shift $U_{\rm dep}$ is
\[
 U_{\rm dep}=-d+\sqrt{(d+U)^2+\kappa\gamma_2/2+\gamma_2^2/4}.
\]
A $5\%$ bias allowance on $U_{\rm fit}$ gives limiting values of
$r$ of approximately $0.0525$, $0.0552$ and $0.0608$, respectively. Thus $r\leq0.05$
is sufficient at all three working points. For a fixed reference, a
fractional bias in $U_{\rm fit}$ is magnified in the material estimate by
$|U_{\rm fit}/U_m|$ if the background subtraction is appreciable.

\textbf{Loss constraint at the probe wavelength.}
The open-aperture Z-scan trace shown in the
	inset of Fig.~5 in Ref.~\cite{ChewJNOPM2024}
	reveals no significant nonlinear absorption
	at a laser center wavelength of
	$1560\,\mathrm{nm}$ and a peak intensity of
	$6.2\,\mathrm{GW/cm^2}$. The authors attribute
	this to the $0.2\%$ linear absorption of the
	monolayer, which lies below the $1\%$ sensitivity
	of their setup, and note that nonlinear absorption
	could still lie within the noise. They provide no quantitative
	upper bound on the nonlinear absorption coefficient.
	The signed absorption coefficient of
	$-31\pm0.8\,\mathrm{cm/MW}$ reported at
	$2\,\mu\mathrm{m}$ in Ref.~\cite{PanN2020}
	was obtained in a model including saturable absorption. Its magnitude is not a positive two-photon Lindblad loss coefficient and does not constrain that loss at $1550\,\mathrm{nm}$.

For a positive two-photon absorption coefficient
$\beta_{\rm abs}$, assuming matched modal weights
and negligible background Kerr contribution,
$r=\lambda\beta_{\rm abs}/(4\pi|n_2|)$.
	If the value $n_2=1.4\times10^{-13}\,\mathrm{m^2/W}$ reported near $1560\,\mathrm{nm}$ in Ref.~\cite{ChewJNOPM2024} is taken as an illustrative value at the probe wavelength, the target
	$r\leq0.05$ at $1550\,\mathrm{nm}$ requires
	$\beta_{\rm abs}\leq5.68\,\mathrm{cm/MW}$.

Within the weak-drive model, a symmetric
	detuning scan can distinguish the coherent Kerr
	contribution from two-photon loss.
	Defining
	$S(\Delta)=(\Delta^2+\kappa^2/4)
	[1/g^{(2)}(0;\Delta)-1]$ gives
	$U=[S(\Delta)-S(-\Delta)]/(4\Delta)$
	for $\Delta\neq0$, provided that $\kappa$
	and the resonance center are accurately calibrated.
	The recovered $U$ includes the cavity background.
	The sum
	$S(\Delta)+S(-\Delta)=2(U^2+\kappa\gamma_2/2+\gamma_2^2/4)$
	then gives $\gamma_2$ once $U$ is known.

For the joint correlation and mean photon-number
scan of Sec.~\ref{sec:joint}, with $N=8$,
$M=3.14\times10^{10}$, negligible residual coherent leakage, and true $r=0$, fitting $\gamma_2$ together with
$U$, $\kappa$, $\Delta_0$, and the singles
normalization gives local standard errors in $r$
of $0.223$, $0.113$, and $0.059$ at the three
working points, respectively, using the joint
count covariance.
These uncertainties exceed the target
	$r=0.05$ and do not constitute upper confidence
	limits at the physical boundary.
	Establishing the required loss constraint
	therefore requires an independent measurement
	or a sufficiently precise scan at the probe
	wavelength.

In the weak-drive limit, the probability of retaining both photons from
one preparation scales as $\eta^2$ for independent linear detection with
single-photon efficiency $\eta$. The two-photon probability scales as
$\Omega^4$ at fixed $U$, $\kappa$ and detuning, giving
$M_{20}\propto\eta^{-2}\Omega^{-4}$ to leading order. For equal
dark-to-signal ratios $x=D/R_s$ in the two arms, uncorrelated Poisson dark
counts change the zero-delay correlation by
$\delta g^{(2)}=(1-g^{(2)})(2x+x^2)/(1+x)^2$.
Here $D$ and $R_s$ are the dark and detected signal rates per arm. For
$x=0.019$, the contrast falls by $3.69\%$, yielding depth biases of
$-3.9\%$, $-4.1\%$ and $-4.5\%$ at the nominal minima if left
uncorrected. An output measurement also requires the detector timing
response and the uncertainties of these rate calibrations.

\section{Comparison with Z-Scan}\label{sec.6}

In conventional Z-scan measurements, the
	nonlinear phase shift is proportional to the
	excitation intensity,
	$\Delta\Phi_0=2\pi n_2 I_0 L_{\rm eff}/\lambda$
	\cite{ChewJNOPM2024}, where $I_0$ is the peak
	intensity at the focus and $L_{\rm eff}$ is the
	effective interaction length.
	In contrast, the normalized photon-correlation
	signal in Eq.~\eqref{eq:g2} retains its sensitivity
	to $U$ and is independent of the drive amplitude
	to leading order in the weak-driving limit.
	This enables Kerr estimation under weak optical
	excitation, at the cost of an increased number
	of preparations as the drive is reduced.

For the parameters in Table~\ref{tab:params}, the uniform-mode estimate
	$I=c_0\hbar\omega_c\bar n/(n_0V_{\rm eff})$ with $n_0=2$ gives approximately
	$62$--$73\,\mathrm{W/cm^2}$ at the three
	near-optimal detunings in Table~\ref{tab:prec}.
	As summarized in Table~\ref{tab:zscan},
	this equivalent continuous-wave intracavity intensity
	is about eight orders of magnitude below
	the pulsed peak intensity reported by
	Chew \textit{et al.}~\cite{ChewJNOPM2024}.
	This shows how photon-correlation
	measurements can probe Kerr nonlinearities
	under weak optical excitation.
	Because a thermo-optic response much slower than $1/\kappa$
	follows the mean intracavity power, it does not enter $U$
	and acts only as a slow detuning drift, to which the depth
	estimate at the correlation minimum is first-order insensitive.

Chew \textit{et al.} obtained
	$n_2=1.4\times10^{-13}\,\mathrm{m^2/W}$
	for monolayer MoS$_2$ after subtracting the
	polydimethylsiloxane substrate contribution
	and assuming a film thickness of $0.7\,\mathrm{nm}$
	(atomic-force-microscopy apparent height $0.8\,\mathrm{nm}$)
	\cite{ChewJNOPM2024}.
	Predicting the corresponding cavity Kerr coefficient
	requires consistent tensor and thickness conventions
	and the normalized mode overlap $\mathcal I_m$
	of the coated cavity.
	The third-order response also depends on the
	optical frequency and nonlinear process
	\cite{JiaM2023,InukaiPRB2023}.
	The intensity comparison concerns excitation conditions rather than measurement precision or total optical energy; the three illustrative values of $U/\kappa$ are not inferred from that Z-scan sample.
\begin{table*}[t]
	\caption{Comparison of the proposed cavity
		protocol with the time-resolved Z-scan experiment
		on monolayer MoS$_2$~\cite{ChewJNOPM2024}.
		The nonlinear signal refers to leading-order weak-excitation behavior at fixed $U$, $\Delta$, and $\kappa$ for the cavity and fixed sample parameters for Z-scan. The intensity ratio
		compares the estimated intracavity average
		intensity with the reported pulsed peak intensity.}
	\label{tab:zscan}
	\begin{ruledtabular}
		\begin{tabular}{lll}
			Parameter & This work & Z-scan \\
			\hline
			Excitation & Continuous wave & Pulsed \\
			Wavelength & $1550\,\mathrm{nm}$
			& $1560\,\mathrm{nm}$ \\
			Observable & $g^{(2)}(0)$ & Time-resolved closed-aperture transmittance \\
			Nonlinear signal & $1-g^{(2)}(0)\sim\Omega^0$ & $\Delta\Phi_0\propto I_0$ \\
			Intensity measure & Estimated intracavity average & Pulsed peak \\
Intensity & $\sim62$--$73\,\mathrm{W/cm^2}$
			& $6.2\,\mathrm{GW/cm^2}$ \\
			Normalized intensity & $\sim10^{-8}$ & $1$ \\
		\end{tabular}
	\end{ruledtabular}
\end{table*}

\section{Conclusion}\label{sec.7}
The operating detuning controls the trade-off between statistical precision
and sensitivity to detuning calibration in a cavity Kerr measurement. Near the information optimum, ideal
photon-number measurements need fewer independent preparations. At the
correlation minimum, the depth estimate is insensitive to detuning error
to first order. At $U=0.10\kappa$ this protection costs approximately
a factor of two in preparations for the same counting precision. Output
measurements require a separate account of the detected counts over the
observation interval.

Converting the fitted Kerr coefficient to $\mathrm{Re}\,\chi^{(3)}_{yyyy}$ requires
a matched Kerr reference and the normalized overlap of the coated mode.
In the uniform-overlap example, linewidth, area and thickness calibrations
alone contribute $22.4\%$ relative uncertainty. Reducing the area
uncertainty improves the material precision once this contribution
dominates. For a particular film, a bound on two-photon loss at the
probe wavelength is also needed to control the bias of the real-part
estimate.

\begin{acknowledgments}
	This work was supported by the Natural Science Foundation of Jilin Province (Grant No. 20240101013JC); the National Natural Science Foundation of China (Grant Nos. 62475226, 62101479, 62665015, 62671543, and 12375020); the Young Talents Support Project of the Association of Science and Technology of Jilin Province (Grant No. QT202425); the Department of Education Research Project of Jilin Province (Grant No. JJKH20262172BS); and the Doctoral Candidate Support Program of the Association of Science and Technology of Jilin Province (Grant No. BST202527).
\end{acknowledgments}

\section*{Data availability}
The data that support the findings of this article are available within the article and from the corresponding authors upon reasonable request. 

\section*{Conflicts of interest}
The authors declare no conflicts of interest.

\section*{AI Use Disclosure}
The authors used DeepSeek (model DeepSeek-V4-Flash) to assist with manuscript revision, language editing, and consistency checks of analytical derivations and numerical results. The authors directed its use, critically evaluated and independently verified the AI outputs, and take full responsibility for the content of the manuscript.

\appendix
\section{Record Implementation}
\label{app:hbt}\label{app:win}
We compare two measurement models. The first uses a balanced beam
splitter and two ideal on/off detectors on each independently prepared
mode. The second averages a continuously emitted field's correlation over
a finite delay window.

\textbf{Ideal HBT click-count penalty.} The two-detector click probabilities $P_{ij}$, with $i,j\in\{0,1\}$ indicating no click ($0$) or a click ($1$) in the respective arms, are
\begin{equation}
P_{00}=p_0,\qquad P_{10}=P_{01}=\sum_{n\ge1}p_n2^{-n},\qquad
P_{11}=\sum_{n\ge2}p_n(1-2^{1-n}).
\end{equation}
Let $N_c$ be the number of preparations in which both detectors click,
and $N_1,N_2$ the total clicks in the respective arms over $M$
preparations. The normalized HBT click estimator $\widehat g_{\rm HBT}$ is
\begin{equation}
 \widehat g_{\rm HBT}=\frac{N_c/M}{(N_1/M)(N_2/M)}
                     =\frac{M N_c}{N_1N_2}.
\end{equation}
In the weak-drive limit it estimates $g^{(2)}(0)$. Its leading variance
follows from the four-outcome covariance. At the detunings of Table~\ref{tab:prec}, the ratios of effective HBT information to the intracavity QFI are $4.21\%$, $4.49\%$ and $5.21\%$,
against $8.4\%$, $9.0\%$ and $10.4\%$ for the ordered-pair record.
Only half of the two-photon outcomes split between the detectors, reducing
the effective information of the normalized click estimator by about a
factor of two at these working points. These values assume unit efficiency
and negligible dark counts, dead time and coherent background.

\textbf{Windowed pair-count record.} For the output measurement, quantum
regression gives the delayed correlation $g^{(2)}(\tau)$, whose mean over
a rectangular acceptance window of positive-delay width $\tau_w$ is
\begin{equation}
G(U)=\frac{1}{\tau_w}\int_0^{\tau_w} g^{(2)}(\tau;U)\,{\rm d}\tau .
\end{equation}
The modulation ratio $(1-G)/(1-g^{(2)}(0))$ and the derivative ratio
$(\partial G/\partial U)/(\partial g^{(2)}(0)/\partial U)$ are $0.9995$ and
$0.9994$ at $\kappa\tau_w=0.1$ and $0.957$ and $0.954$ at $\kappa\tau_w=1$ for
$U=0.05\kappa$ at its information optimum. For $\kappa\tau_w=1$ the
contrast falls by about $4$--$5\%$ at the three information optima and
about $6\%$ at the nominal minima. These are changes in the accepted
mean. Evaluating the precision of the recorded data also requires their
count covariance.

\textbf{Finite-window acquisition time.}
	For a balanced splitter with unit detection
	efficiencies, vacuum input at the collection port,
	and negligible coherent leakage, the singles rates
	are $R_1=R_2=\kappa_e\bar n/2$.
	In the weak-driving limit with $\gamma_2=0$,
	\begin{equation}
	g^{(2)}(\tau)=
	\left|1-\frac{
		U e^{-(\kappa/2+i\Delta)|\tau|}
	}{\Delta+U-i\kappa/2}\right|^2.
	\end{equation}
	For a symmetric acceptance window $|\tau|\leq\tau_w$ and $T\gg\tau_w$, the expected coincidence count
	is $\Lambda\simeq2T\tau_wR_1R_2G$.
	In the sparse-coincidence regime
	($R_i\tau_w\ll1$), approximating the coincidence-count variance by the mean
	and neglecting singles-normalization
	noise, the acquisition time for a $20\%$
	relative statistical uncertainty in $U$ is
	\begin{equation}
	T_{20}\simeq
	\frac{25G}{
		2\tau_wR_1R_2U^2(\partial_U G)^2}.
	\end{equation}
	For $\kappa_e=\kappa/2$, $\kappa\tau_w=1$,
	$\kappa/2\pi=50\,\mathrm{MHz}$, and
	$\Omega=0.01\kappa$, minimizing $T_{20}$
	over positive detunings gives $957$, $224$,
	and $50.9\,\mathrm{s}$ for $U/\kappa=0.05$,
	$0.10$, and $0.20$, respectively.
	At the corresponding zero-delay correlation
	minima, the times are $1847$, $474$,
	and $128\,\mathrm{s}$.
	These estimates rely on the Poisson approximation
	rather than the full joint statistics of
	the detection time tags.

\section{Numerical Checks}\label{app:num}

\textbf{Fock-space convergence.}
At the three working points, the QFI values
	obtained with $N=6$ and $12$ agree to the precision
	reported in Table~\ref{tab:prec}.
	At $U=5\kappa$, the relative difference in $F_q$
	between $N=18$ and $20$ is less than $10^{-6}$,
	while the weak-drive expression for $g^{(2)}(0)$
	agrees with the numerical $\mu_2/\mu_1^2$
	to within a relative difference of $8\times10^{-4}$
	for $N=12$ and $16$.
	The QFI calculations in Fig.~\ref{fig:regime} and the joint scan use $N=8$, whereas
	Fig.~\ref{fig:qcrb} and Table~\ref{tab:prec}
	use $N=6$.
	The counting curve in Fig.~\ref{fig:design} is reproduced by the leading-order variance $v_2\simeq2\mu_2/\mu_1^4$. The finite-drive check below uses $N=12$.

\textbf{Finite drive.}
Equation~\eqref{eq:g2} holds in the weak-drive limit. We evaluated the
full steady-state correlation at the nominal weak-drive minimum and
applied Eq.~\eqref{eq:dep}. At $\Omega/\kappa=0.01$, $0.1$ and $0.3$
the depth biases are $-0.004$ to $-0.014\%$, $-0.39$, $-0.76$ and
$-1.40\%$, and $-3.37$, $-6.26$
and $-10.76\%$ at the three working points. The dip-position inversion is more
sensitive: $-2.12$, $-3.69$ and $-5.65\%$ at $\Omega=0.1\kappa$ and $-20.8$,
$-34.2$ and $-47.9\%$ at $0.3\kappa$, because the finite drive populates higher
Fock states and broadens the dip in a way the lossless form cannot absorb. At
and below $\Omega=0.1\kappa$ the depth bias is under $1.5\%$, well inside the
$20\%$ target; at $0.3\kappa$ it reaches $11\%$ and must be avoided or corrected
by fitting the full master equation. The working points in
Table~\ref{tab:prec} use $\Omega=0.01\kappa$. With two-photon loss
included, the jump rate is $\gamma_2\langle a^{\dagger 2}a^2\rangle$,
and $\gamma_2$ must be constrained independently as
discussed in Sec.~\ref{sec.5}.

\section{Mode-Energy Conversion}\label{app:chi}

Let $N_e=\int_{\rm all}\varepsilon_r(\mathbf r)|\mathbf e(\mathbf r)|^2\,dV$ be the normalization integral for the coated linear mode. The positive-frequency field is
$\hat{\mathbf E}^{(+)}_{\rm lin}=\boldsymbol{\mathcal E}a$ with
$\boldsymbol{\mathcal E}=\sqrt{\hbar\omega_c/(2\varepsilon_0N_e)}\,\mathbf e$.
Vacuum has $\varepsilon_r=1$. The film and nitride enter $N_e$ through
their local linear permittivities.

Take the local, instantaneous response projected along $y$ and let
$\varepsilon_L=\varepsilon_0\varepsilon_r$ denote the local linear permittivity. With $D_y$ denoting the $y$ component of the electric displacement, inverting
$D_y=\varepsilon_L E_y+\varepsilon_0\chi E_y^3$ at fixed $D_y$ gives
the electric energy density to first order in $\chi$~\cite{QuesadaOL2017},
\begin{equation}
 \int_0^{D_y}E_y(D')\,dD'
 =\frac{D_y^2}{2\varepsilon_L}
 -\frac{\varepsilon_0\chi}{4}\left(\frac{D_y}{\varepsilon_L}\right)^4
 +O(\chi^2).
\end{equation}
In the quartic term, $D_y/\varepsilon_L$ is the linear-mode field
$\mathcal E_y a+\mathcal E_y^*a^\dagger$, with $\mathcal E_y$ the $y$ component of $\boldsymbol{\mathcal E}$. Six resonant orderings contribute
to $a^{\dagger 2}a^2$ upon normal ordering. Constant and linear-in-number
terms shift the energy origin and the calibrated resonance. The film
therefore contributes
\begin{equation}
 U_m=-\frac{6\varepsilon_0}{4\hbar}\int_m \chi|\mathcal E_y|^4\,dV
 =-\frac{3\hbar\omega_c^2}{8\varepsilon_0}
   \frac{\int_m\chi(\mathbf r)|e_y(\mathbf r)|^4\,dV}{N_e^2}.
\end{equation}
For uniform $\chi$ this gives Eq.~\eqref{eq:chi}. The fixed-displacement energy yields the prefactor $-3/8$ in the angular-frequency convention of Eq.~(1).
Division by $\hbar$ converts energy to angular frequency. A separate
factor of two follows from the material-induced energy correction $E_n^{(m)}=\hbar U_m n(n-1)$, which gives
a material contribution $2U_m$ to $(E_2-2E_1+E_0)/\hbar$, where $E_n$ is the energy of the $n$-photon level.

\bibliography{manuscript}
\end{document}